\documentclass[10pt,twocolumn]{article}
\usepackage[a4paper,hmargin=1.8cm,top=2.0cm,bottom=2.2cm,columnsep=0.65cm]{geometry}
\usepackage{amsmath,amssymb}
\usepackage{graphicx}
\usepackage{booktabs}
\usepackage{array}
\usepackage{xcolor}
\usepackage{microtype}
\usepackage{titlesec}
\titleformat{\section}{\normalfont\bfseries\centering}{\thesection.}{0.5em}{\MakeUppercase}
\titlespacing*{\section}{0pt}{2.2ex plus .8ex minus .2ex}{1.0ex plus .2ex}
\titleformat{\subsection}{\normalfont\bfseries}{\thesubsection.}{0.5em}{}
\titlespacing*{\subsection}{0pt}{1.8ex plus .8ex minus .2ex}{0.8ex plus .2ex}
\titleformat{\subsubsection}{\normalfont\itshape}{\thesubsubsection.}{0.5em}{}
\usepackage[colorlinks=true,linkcolor=blue!50!black,citecolor=blue!50!black,urlcolor=blue!50!black]{hyperref}

\newcommand{\E}{\mathcal{E}}
\newcommand{\U}{\mathcal{U}}
\newcommand{\bxi}{\bar{\xi}}
\newcommand{\kt}{\tilde{\kappa}}
\newcommand{\Msun}{M_\odot}

\title{Energy of test particles and black holes\\ with a cosmological constant}
\author{Alejandro Corichi\\[2pt]
{\small Centro de Ciencias Matem\'aticas, Universidad Nacional Aut\'onoma de M\'exico,}\\
{\small UNAM-Campus Morelia, A. Postal 61-3, Morelia, Michoac\'an 58090, Mexico}\\[2pt]
{\small\texttt{corichi@matmor.unam.mx}}}
\date{}

\makeatletter\let\origtwocolfalse\@twocolumnfalse\makeatother
\begin{document}
\twocolumn[
\begin{@twocolumnfalse}
\maketitle
\vspace{-1.5em}
\begin{center}\begin{minipage}{0.86\textwidth}\small
The conserved energy of a test particle on a static spacetime contains a gravitational potential energy, but its meaning depends on the normalization of the Killing field, which in asymptotically flat spacetimes is fixed at infinity. We study what replaces infinity in the Schwarzschild--(anti-)de Sitter family. For test matter, global energy balance with a horizon holds for every constant normalization once the horizon mass is defined consistently, so it cannot by itself select the normalization. Finite processes fix the horizon mass as a function of horizon data; what remains is the unit in which the energy of matter is measured, set by distinguished reference observers. For $\Lambda>0$, the static geodesic observers at $r_i=(3\mu/\Lambda)^{1/3}$ take over every role of infinity. They normalize the energy, fix the zero of the potential energy, mark the separatrix of radial motion and the end of the family of circular orbits, and provide the common unit in which test matter and both horizons satisfy an explicit energy balance. This radius is the maximum turnaround radius of cosmology, and we show that it bounds the apocenter of every bound geodesic. It is unstable at the mass-independent rate $\sqrt\Lambda$, corresponding to about $10$~Gyr, and we prove that $2\pi T_c<\sqrt\Lambda<2\pi T_b$ for the horizon temperatures these observers measure, with equality only at the Nariai limit. We also give a normalization-independent efficiency for thin discs. For $\Lambda<0$, no static observer is geodesic, the normalization is fixed by the asymptotic symmetries, and the potential energy is confining.

\end{minipage}\end{center}
\vspace{1.2em}
\end{@twocolumnfalse}
]

\section{Introduction}
\label{sec:intro}

The concept of energy in general relativity is rather subtle. The geometry is itself a dynamical variable, and as a consequence there is no meaningful notion of a local energy density for the gravitational field. There are, nevertheless, situations in which conserved quantities with the interpretation of energy do exist. For isolated systems one has the ADM energy at spatial infinity and the Bondi energy at null infinity, and for stationary spacetimes the Komar integrals. Further down in the ladder of complexity, a test particle moving on a stationary background has a conserved quantity $\E=-p_a\xi^a$, constructed from its four-momentum and the timelike Killing field $\xi^a$.

In a recent review~\cite{review} we revisited this quantity for asymptotically flat black holes. Its interpretation is simple: $\E$ is the generalized kinetic energy of the particle as measured by an inertial observer at infinity, and at the same time the total energy of the particle, rest and kinetic energy plus a gravitational potential energy. That potential energy has all the properties one would expect: it reduces to $-Mm/r$ far away, it is negative, and it generates the force needed to hold a particle in place. Furthermore, when the particle falls into the black hole, the horizon mass defined by the isolated horizons formalism~\cite{IH} increases by exactly $\E$, so that energy is conserved in a global sense. There is, however, an ingredient that is implicit in all of these statements: the Killing field is normalized so that its norm tends to one at infinity. Is that normalization merely a convention? As we shall see, it is not. It is a choice of the observers with respect to whom energy is measured, and asymptotic flatness happens to supply a canonical choice.

A nonvanishing cosmological constant removes that canonical choice. The case $\Lambda>0$ is the one realized in Nature~\cite{Planck}. In a universe dominated by a positive cosmological constant, any isolated system ends up in a static region bounded by a cosmological horizon, and there is no asymptotically flat region in which to place the inertial observers. The case $\Lambda<0$ has been central to black hole thermodynamics~\cite{HawkingPage} and holography~\cite{Maldacena,Witten}. There is a conformal boundary at infinity, but the norm of the static Killing field diverges there, and no observer with unit four-velocity lives near it. In both cases one must decide which observers define energy, and that decision affects potential energies, binding energies, horizon masses and horizon temperatures.

The question of mass and energy in the presence of a cosmological constant has a long history. Gibbons and Hawking~\cite{GibbonsHawking} assigned the mass parameter $\mu$ to the black hole horizon of Schwarzschild--de Sitter and $-\mu$ to the cosmological horizon. Abbott and Deser~\cite{AbbottDeser} defined conserved charges for spacetimes that approach (anti-)de Sitter space. Later proposals based on the asymptotic future assign Schwarzschild--de Sitter a smaller mass than de Sitter space itself~\cite{BBM,GhezelbashMann}, and a positive energy theorem has been proven for asymptotically de Sitter spacetimes~\cite{KastorTraschen}. Euclidean methods allow either horizon to be treated as a boundary~\cite{GT}. Within the isolated horizons formalism, masses and energies were assigned to both horizons in~\cite{CG}, using a normalization of the Killing field due to Bousso and Hawking~\cite{BoussoHawking}. The temperature of Schwarzschild--de Sitter black holes has been similarly debated, with the Bousso--Hawking normalized temperature competing with several effective temperatures built from both horizons~\cite{LiMaMa,KantiPappas}. Most of this literature concerns the mass of the spacetime or of the horizons. The complementary question, what the energy of a test particle is and to whom it refers, was only briefly addressed for $\Lambda>0$ in~\cite{review}.

The purpose of this paper is to give a self-contained account of the energetics of test particles on black hole spacetimes with either sign of $\Lambda$, and to draw out its physical and cosmological consequences. We shall be guided by a few simple questions. Which observers should play the role of the inertial observers at infinity? What is the gravitational potential energy of a particle at rest, and what force does it generate? Is energy conserved when the particle falls into the black hole, or when it crosses a cosmological horizon? And does the answer depend on the sign of $\Lambda$?

As we shall see, the two signs are complementary. For $\Lambda>0$ there is no canonical asymptotic normalization, but there is a static observer that is in free fall, at the radius $r_i=(3\mu/\Lambda)^{1/3}$ where the attraction of the black hole is balanced by the cosmic repulsion. For $\Lambda<0$ the asymptotic symmetries provide a canonical normalization, but no static observer is in free fall.

Let us be explicit about what is known and what is new. Several of the ingredients we use are not new. The static radius $r_i$ and the geodesic structure of the Kottler family were analyzed by Stuchl\'ik and collaborators~\cite{StuchlikHledik,StuchlikSlany}, including the outermost stable circular orbit and the value of $\Lambda\mu^2$ beyond which stable circular orbits disappear; see also~\cite{Rezzolla,Boonserm}, and~\cite{Cruz} for the anti-de Sitter case. The same radius was introduced in cosmology as the maximum turnaround radius~\cite{Pavlidou,Faraoni} and as the zero-gravity radius~\cite{Chernin}. The normalization at $r_i$ is due to Bousso and Hawking~\cite{BoussoHawking}, who also observed that the normalized temperatures reach $\sqrt\Lambda/2\pi$ at the Nariai limit, and it was used to define horizon masses and energies in~\cite{CG}. What we add is a unified energetic treatment of test particles, in which the normalization is understood as a choice of reference observers. Within it we obtain the following results, which, to the best of our knowledge, have not been stated before:
\begin{itemize}
\item Global energy balance between a test particle and a horizon holds for \emph{every} constant normalization, provided the horizon mass is defined with the same Killing field (Sec.~\ref{sec:horizons}). At the level of test particles it therefore cannot select the normalization. Combined with the result of~\cite{shells}, that exact balance for finite processes fixes the horizon mass as a function of horizon data alone, this leads to a clear division of labour. The horizon data fix the form of the horizon mass, and distinguished reference observers fix the unit in which the energy of matter, and hence the horizon mass, is measured.
\item For $\Lambda>0$, the sphere $r_i$ takes over every role of infinity. It is the zero of a gravitational potential energy with the same properties as in the flat case~\cite{review}, and it provides the common unit for an explicit balance between test matter and the energies of both horizons, for either channel of absorption.
\item The sphere $r_i$ bounds the apocenter of every bound geodesic, not only of radial ones. This gives a short derivation of the maximum turnaround radius within exact Schwarzschild--de Sitter.
\item The sphere $r_i$ is unstable at the rate $\lambda=\sqrt\Lambda$, for any mass. This rate is bracketed by the horizon temperatures measured at $r_i$, $2\pi T_c<\lambda<2\pi T_b$, with equality only at the Nariai limit. The proof rests on a function that decreases monotonically across the static patch.
\item The outermost stable circular orbit carries more energy than a particle at rest at $r_i$. The disc efficiency defined as a ratio of energies is independent of the normalization and vanishes when the window of stable orbits closes.
\item For $\Lambda<0$, the asymptotic normalization is that of the inertial observer at the centre of pure anti-de Sitter space. The potential energy is confining and reduces to the Newtonian conventions, and the horizon mass equals the asymptotic charge, which restores the flat-space energy balance.
\end{itemize}
Recent work has emphasized that physics in de Sitter space is most naturally described with respect to an observer in the static patch~\cite{CLPW}, and that the thermodynamics of cosmological horizons depends on the choice of ensemble and of normalization~\cite{BanihashemiJacobson,KantiPappas}. The present paper offers a classical counterpart of that point of view, at the level of test particles.

The structure of the paper is as follows. In Sec.~\ref{sec:general} we review the notions of energy for test particles on stationary spacetimes, formulate the normalization problem, and collect the facts about horizons that we shall need. Sec.~\ref{sec:kottler} introduces the Kottler family and the results that hold for both signs of $\Lambda$. Secs.~\ref{sec:dS} and~\ref{sec:AdS} treat the de Sitter and anti-de Sitter cases. In Sec.~\ref{sec:local} we comment on descriptions based on local observers close to the horizon, and we end with a discussion in Sec.~\ref{sec:discussion}. Two appendices collect the derivations of the results on circular orbits and on horizon masses. We use geometric units $G=c=1$ and the abstract index notation of~\cite{Wald84}.

\section{Energy of test particles on stationary spacetimes}
\label{sec:general}

\subsection{Conserved energy and the energy measured by an observer}

Let us start by recalling the notion of energy in special relativity. There one has a family of preferred global inertial observers, whose four-velocities $\xi_o^a$ are normalized Killing fields, $\xi_{oa}\xi_o^a=-1$. The energy of a particle with four-momentum $p^a$, as measured by such an observer, is $E=-\xi_{oa}p^a=m\gamma$, with $m^2=-p_ap^a$ the rest mass and $\gamma$ the Lorentz factor of the particle relative to the observer. For small velocities $E\simeq m+\tfrac12mv^2$, and we shall call $E$ the \emph{generalized kinetic energy} (GKE) of the particle.

In general relativity there are no global inertial observers, but any observer with four-velocity $w^a$ can measure the GKE of a particle that passes by, $E=-w_ap^a$. This quantity is defined for any observer and any particle, without restrictions on the spacetime. Precisely for that reason, it carries no information about the gravitational field: by the equivalence principle, the observer is effectively measuring in a local inertial frame, where gravity has been transformed away.

When the spacetime is stationary, with a timelike Killing field $\xi^a$, there is another quantity,
\begin{equation}
\E=-p_a\xi^a ,
\label{eq:E}
\end{equation}
which is conserved along geodesics: $u^b\nabla_b\E=-m(u^au^b\nabla_b\xi_a+\xi_au^b\nabla_bu^a)=0$, the first term vanishing by Killing's equation and the second by the geodesic equation. What is its physical interpretation? In an asymptotically flat spacetime, with $\xi$ normalized at infinity, $\E$ is the GKE measured by an inertial observer at infinity. But $\E$ is also the natural candidate for the \emph{total} energy of the particle, including its gravitational potential energy, just as the conserved energy of Newtonian mechanics includes the potential energy~\cite{review}.

\subsection{Potential energy and forces}

The static observers follow the orbits of $\xi^a$, with four-velocity $w^a=\xi^a/V$, where $V=|\xi_a\xi^a|^{1/2}$ is the redshift factor. Then
\begin{equation}
\E=VE,\qquad \U\equiv\E-E=E\,(V-1),
\label{eq:U}
\end{equation}
where $E$ is the GKE measured by the local static observer and $\U$ is the general relativistic generalization of the gravitational potential energy~\cite{review}. Note that $\U$ is proportional to $E=m\gamma$, so that it depends on the state of motion of the particle and not only on its position. This reflects the fact that gravity couples to the total energy of an object, kinetic energy included, and has no Newtonian counterpart. For a particle at rest,
\begin{equation}
\E_{\rm res}=mV,\qquad \U_{\rm res}=m\,(V-1),
\label{eq:Ures}
\end{equation}
and the potential energy depends on position only.

To hold a particle at rest one has to apply a force $F=ma$, where $a$ is the magnitude of the acceleration of the static observer. In terms of the proper radial distance $s$, the potential energy satisfies
\begin{equation}
\frac{d\U_{\rm res}}{ds}=V\,F .
\label{eq:dUds}
\end{equation}
The right-hand side is the redshifted force, namely the force that must be applied, through an idealized massless rope, by an agent sitting where $V=1$. This is the relation directly tied to energy balance: the work done by that agent along a proper displacement equals the change in the conserved energy, $d\E_{\rm res}=VF\,ds$. In particular, if the particle is lowered quasi-statically from the place where $V=1$ to a point with redshift $V$, the agent receives the work $m-\E_{\rm res}=m(1-V)$. As the particle approaches a Killing horizon, where $V\to0$, the agent extracts essentially all of its rest energy. This is the Geroch process~\cite{Bekenstein}, which will play a role below.

The same considerations apply to matter fields. For a stress-energy tensor $T_{ab}$, the current $\tilde j^a=T^a{}_b\xi^b$ is conserved, and its flux through a Cauchy surface defines a conserved energy that differs from the energy measured by the local observers $w^a$ by the redshift factor. We shall restrict ourselves to point particles, but the discussion of normalization below applies equally to fields.

\subsection{The normalization problem}
\label{sec:normalization}

Let us now come to the main issue of this paper. A Killing field is defined only up to a constant factor: if $\xi^a$ is a Killing field, so is $\alpha\xi^a$. Under $\xi\to\alpha\xi$,
\begin{equation}
\E\to\alpha\E,\qquad V\to\alpha V,\qquad \E_{\rm res}=mV\to\alpha\,\E_{\rm res},
\end{equation}
while the GKE measured by any observer is unchanged. What, then, does the normalization mean physically? It selects the \emph{reference observers}, those static observers for which $V=1$. For them, and only for them, $\E$ coincides with the GKE they measure, and the potential energy of a particle at rest vanishes. In other words, the normalization decides with respect to whom energy is measured, and where the zero of the potential energy lies.

In an asymptotically flat spacetime the reference observers are at infinity, where they are inertial, and the choice $V\to1$ is canonical. With a cosmological constant the situation is different, and we need criteria. We shall consider the following:
\begin{itemize}
\item[(i)] \emph{Observer interpretation.} The reference observers should be invariantly defined, and preferably inertial, as the observers at infinity are.
\item[(ii)] \emph{Limits.} As $\Lambda\to0$, the normalization should reduce to the asymptotically flat one. As the black hole disappears, $\mu\to0$, it should reduce to the natural one for empty (anti-)de Sitter space.
\item[(iii)] \emph{Energy balance.} There should be a horizon mass that grows by exactly $\E$ when the particle is absorbed, so that energy is conserved globally.
\item[(iv)] \emph{Thermodynamics.} The temperature assigned to a horizon should be one that some observer actually measures.
\end{itemize}
As we shall see in Sec.~\ref{sec:horizons}, at the level of test particles criterion (iii) is satisfied by \emph{every} constant normalization, provided the horizon mass is defined with the same Killing field as the particle energy. For test particles it is therefore not selective. Beyond the test limit it becomes restrictive: exact processes with thin shells show that the horizon mass must be a function of horizon data alone, and they fix that function once the energy of the infalling matter has been defined~\cite{shells}. What remains free is the unit in which that energy is measured, and this is where criteria (i) and (iv) come in.

\subsection{Horizons and the first law}
\label{sec:horizons}

The isolated horizons formalism~\cite{IH,IHmechanics} assigns a mass to a horizon in equilibrium by means of a first law,
\begin{equation}
\delta M_\Delta=\frac{\kappa}{8\pi}\,\delta A,
\label{eq:firstlaw}
\end{equation}
where $A$ is the horizon area. The surface gravity $\kappa$ is defined by $k^a\nabla_ak^b=\kappa k^b$ for the null generator $k^a$ of the horizon, and is therefore only defined up to the normalization of $k^a$. For static black holes it is natural to take $k^a$ equal to the static Killing field on the horizon. One then integrates (\ref{eq:firstlaw}) along the family of static solutions, with $M_\Delta=0$ when the area vanishes. In the asymptotically flat case, with $\xi$ normalized at infinity, this gives a horizon mass equal to the ADM mass~\cite{IH}.

When test matter crosses a Killing horizon generated by a Killing field $K^a$, the change of area is governed by the physical process version of the first law~\cite{WaldQFT,GaoWald},
\begin{equation}
\frac{\kappa_K}{8\pi}\,\delta A=\E_K ,
\label{eq:ppfl}
\end{equation}
where $\kappa_K$ is the surface gravity of $K$ and $\E_K=-p_aK^a$ the energy of the matter defined with $K$. Both sides scale in the same way under $K\to\alpha K$. Comparing with (\ref{eq:firstlaw}), we see that a horizon mass defined with the field $K$ grows by exactly the energy of the absorbed particle defined with the same field,
\begin{equation}
\delta M_\Delta=\E_K .
\label{eq:balance}
\end{equation}
This is the general statement behind the global conservation of energy found in~\cite{review}, and it holds for every constant normalization. It fails, however, if the energy of the particle and the surface gravity are defined with different fields, or with a field rescaled by a position-dependent factor; we return to this in Sec.~\ref{sec:local}. Beyond the test-particle limit the requirement becomes much stronger. Since several statements below rely on this result~\cite{shells}, let us summarize the argument. Consider, for $\Lambda=0$, a thin spherical shell of dust with proper mass $m$ and areal radius $R(\tau)$ around a Schwarzschild black hole of mass $M_-$, and let $M_+$ be the total mass. Israel's junction conditions~\cite{Israel} give $a-b=m/R$, with $a=(1-2M_-/R+\dot R^2)^{1/2}$ and $b=(1-2M_+/R+\dot R^2)^{1/2}$, and therefore the exact relation
\[
\Delta M\equiv M_+-M_-=\frac{m\,(a+b)}{2}=m\,a-\frac{m^2}{2R}.
\]
The term $ma$ is the conserved energy (\ref{eq:E}) that the shell would have as a test body in the black hole background, and $m^2/2R$ is its gravitational self-energy. When the shell falls in, Birkhoff's theorem implies that the black hole mass changes from $M_-$ to $M_+$, and every value $\Delta M>0$ can be realized. A horizon energy $F(R_\Delta)$ that depends only on the horizon radius, and grows by exactly $\Delta M$ in every such process, must therefore satisfy $F(2M_+)-F(2M_-)=M_+-M_-$ for all $M_+>M_->0$; with $F\to0$ as $R_\Delta\to0$, this gives $F=R_\Delta/2$, the isolated horizon mass. If, instead, the shell is held at rest and the horizon is normalized with the Killing field that has unit norm at infinity, the horizon is assigned the Komar mass $(b/a)M_-=M_-(1-m/aR)$. This differs from $M_-$ already at first order in $m$, and it changes when the shell is moved, although nothing crosses the horizon. Exact balance for finite processes thus determines the horizon mass uniquely as a function of horizon data, and rules out normalizations inherited from distant observers, such as the one that leads to the Komar mass of the horizon; for distorted black holes see also~\cite{GerochHartle,FairhurstKrishnan}. In the present paper we deal with test particles, and the role of the normalization is to fix the unit in which energies are measured.

There is a further consequence. Suppose an object of proper radius $b$ is lowered to the horizon before being released. Its centre of mass cannot be closer than $b$ to the horizon, and near the horizon $V\simeq\kappa_Ks$, with $s$ the proper distance. The object therefore carries at least $\E_K\gtrsim\kappa_K\,mb$ across, and by (\ref{eq:ppfl})
\begin{equation}
\delta A\gtrsim8\pi mb ,
\label{eq:Bekenstein}
\end{equation}
independently of the normalization. This is Bekenstein's argument~\cite{Bekenstein}; when the thermal atmosphere of the horizon is taken into account, buoyancy modifies it further~\cite{UnruhWald}. Being a statement about areas, it applies unchanged to every horizon in this paper.

\section{The Kottler family}
\label{sec:kottler}

We shall work with the static, spherically symmetric solutions of the vacuum Einstein equations with cosmological constant~\cite{Kottler},
\begin{equation}
ds^2=-f^2\,dt^2+f^{-2}dr^2+r^2d\Omega^2,\qquad f^2=1-\frac{2\mu}{r}-\frac{\Lambda r^2}{3},
\label{eq:Kottler}
\end{equation}
and write $\bxi^a=(\partial/\partial t)^a$ for the unnormalized Killing field and $\ell=\sqrt{3/|\Lambda|}$ for the length scale set by $\Lambda$. The parameter $\mu$ is usually called the mass parameter, and with good reason: by Birkhoff's theorem, which holds in the presence of $\Lambda$, the metric (\ref{eq:Kottler}) is the exterior of any spherically symmetric distribution of matter, and for weak fields $\mu=GM/c^2$ with $M$ its Newtonian mass. Whether $\mu$ is also the mass of the black hole is a different question, to which the answer depends on the sign of $\Lambda$, as we shall see. Several properties hold for both signs, and we collect them here.

\paragraph{Static observers.} The acceleration of the static observers, $a_b=w^c\nabla_cw_b=\nabla_b\ln f$, has outward radial component
\begin{equation}
a(r)=\frac{1}{f}\left(\frac{\mu}{r^2}-\frac{\Lambda r}{3}\right).
\label{eq:accel}
\end{equation}
This is the attraction of the central mass minus the acceleration $\Lambda r/3$ produced by the cosmological constant, which is repulsive for $\Lambda>0$ and confining for $\Lambda<0$. In the weak field regime, $\mu/r\ll1$ and $|\Lambda|r^2\ll1$, one has $f\simeq1+\Phi$, with
\begin{equation}
\Phi(r)=-\frac{\mu}{r}-\frac{\Lambda r^2}{6}
\label{eq:Phi}
\end{equation}
the Newtonian potential of a point mass in the presence of a cosmological constant.

\paragraph{Circular orbits.} For equatorial geodesics with angular momentum $L=mr^2d\phi/d\tau$, the radial equation is
\begin{equation}
\begin{gathered}
\left(\frac{dr}{d\tau}\right)^2=\left(\frac{\bar\E}{m}\right)^2-W_L(r),\\
W_L(r)=f^2\left(1+\frac{L^2}{m^2r^2}\right),
\end{gathered}
\label{eq:radial}
\end{equation}
where $\bar\E=-p_a\bxi^a$ is the energy defined with the unnormalized field. Circular orbits have (Appendix~\ref{app:orbits})
\begin{equation}
\left(\frac{\bar\E}{m}\right)^2=\frac{f^4}{1-3\mu/r},\qquad
\left(\frac{L}{m}\right)^2=\frac{r\,(\mu-\Lambda r^3/3)}{1-3\mu/r},
\label{eq:circular}
\end{equation}
and they are marginally stable, $dL/dr=d\bar\E/dr=0$, where~\cite{StuchlikHledik,StuchlikSlany,Rezzolla,Cruz}
\begin{equation}
\frac{\Lambda}{3}=\frac{\mu\,(r-6\mu)}{r^3(4r-15\mu)} .
\label{eq:marginal}
\end{equation}
It is instructive to compare with the Newtonian problem. For the potential (\ref{eq:Phi}), the epicyclic frequency of circular orbits, $\kappa_{\rm ep}^2=\Phi''+3\Phi'/r$, is
\begin{equation}
\kappa_{\rm ep}^2=\frac{\mu}{r^3}-\frac{4\Lambda}{3}.
\label{eq:epicyclic}
\end{equation}
For $\Lambda>0$ it vanishes at $r^3=3\mu/4\Lambda$, beyond which Newtonian circular orbits are unstable; for $\Lambda<0$ it never vanishes. The Newtonian origin of the outermost stable orbit was pointed out, from the effective potential, in~\cite{Boonserm}. The Newtonian theory has no innermost stable orbit; that one is a relativistic effect, encoded in the factor $(r-6\mu)$ of (\ref{eq:marginal}).

\paragraph{The asymptotically flat benchmark.} For $\Lambda=0$, the innermost stable circular orbit is at $6\mu$, where $\E=\tfrac{2\sqrt2}{3}m$, and the speed measured by static observers is $1/2$. A particle that starts at rest at infinity and spirals in through quasi-circular orbits releases at most $m(1-2\sqrt2/3)\approx0.057\,m$, the efficiency of accretion discs~\cite{review}. We shall see how each of these numbers is modified by $\Lambda$.

\section{de Sitter black holes (\texorpdfstring{$\Lambda>0$}{Lambda>0})}
\label{sec:dS}

\subsection{The static patch}

For $\Lambda>0$, the function
\begin{equation}
\begin{gathered}
\begin{aligned}
f^2&=1-\frac{2\mu}{r}-\frac{r^2}{\ell^2}\\
&=\frac{(r-r_b)(r_c-r)(r+r_b+r_c)}{\ell^2r},
\end{aligned}\\
\ell^2=r_b^2+r_br_c+r_c^2,\qquad 2\mu\ell^2=r_br_c(r_b+r_c),
\end{gathered}
\label{eq:SdS}
\end{equation}
has two positive zeros, the black hole horizon $r_b$ and the cosmological horizon $r_c>r_b$, provided $27\mu^2<\ell^2$, that is, $9\Lambda\mu^2<1$. As $27\mu^2\to\ell^2$ the two horizons approach each other at $r=3\mu=\ell/\sqrt3$; this is the Nariai limit~\cite{Nariai,GinspargPerry}. The Killing field $\bxi$ is timelike only in the static patch $r_b<r<r_c$, which is bounded on both sides by horizons, and this patch is the arena for everything that follows. Note that there is no asymptotic region anywhere in it.\footnote{The region $r>r_c$ is not static, and the asymptotic future infinity $\mathcal I^+$ of de Sitter space is spacelike. Masses defined there~\cite{BBM,GhezelbashMann} refer to a very different region of spacetime from the one in which a test particle, and the observers who measure its energy, actually live.}

\subsection{The geodesic static observer and the normalization}
\label{sec:dSnorm}

From (\ref{eq:accel}), a static observer close to the black hole must accelerate outward in order to remain static. Close to the cosmological horizon she must instead accelerate inward, towards the black hole, to avoid being carried away by the cosmic expansion. In between there is a single sphere where the acceleration vanishes,
\begin{equation}
r_i=(\mu\ell^2)^{1/3}=\left(\frac{3\mu}{\Lambda}\right)^{1/3}.
\label{eq:ri}
\end{equation}
There, the condition $\mu/r^2=\Lambda r/3$ is exactly the Newtonian balance between the attraction of a point mass and the repulsion produced by a cosmological constant. It is remarkable that this balance holds without any approximation in Schwarzschild--de Sitter. The static observers at $r_i$ are geodesic. Since $r_i$ is the maximum of $f^2$, they are in unstable equilibrium: pushed slightly inward, a particle falls into the black hole; pushed slightly outward, it is carried to the cosmological horizon.

These observers are singled out invariantly, by being both static and inertial. It is therefore natural to let them play the role of the observers at infinity, and to normalize the Killing field so that it is their four-velocity:
\begin{equation}
\begin{gathered}
\xi^a=\frac{\bxi^a}{f_i},\qquad f_i^2\equiv f^2(r_i)=1-3\epsilon,\\
\epsilon\equiv\left(\frac{\mu}{\ell}\right)^{2/3}=\left(\frac{\Lambda\mu^2}{3}\right)^{1/3}.
\end{gathered}
\label{eq:norm}
\end{equation}
This normalization was proposed by Bousso and Hawking~\cite{BoussoHawking,BoussoHawking2} in the context of Euclidean instantons, and used in~\cite{CG} to define the masses and energies of both horizons. The redshift factor is
\begin{equation}
V(r)=\frac{f(r)}{f_i}=\left(\frac{1-2\mu/r-r^2/\ell^2}{1-3\epsilon}\right)^{1/2}.
\label{eq:VdS}
\end{equation}
It vanishes at both horizons, equals one at $r_i$, and is smaller than one everywhere else. The small parameter $\epsilon=\mu/r_i=r_i^2/\ell^2$ measures how close the black hole is to the Nariai limit, $\epsilon=1/3$, and it controls every correction due to $\Lambda$ below.

How does this choice fare with respect to the criteria of Sec.~\ref{sec:normalization}? Criterion (i) is satisfied by construction. As for (ii): when $\Lambda\to0$ at fixed $\mu$, $r_i\to\infty$ and $f_i\to1$, so the reference observers recede to infinity and the asymptotically flat normalization is recovered. When $\mu\to0$ at fixed $\Lambda$, $r_i\to0$ and $f_i\to1$, and the reference observer becomes the geodesic observer at the origin of the static patch of de Sitter space, the observer with respect to whom de Sitter space is usually described. Criteria (iii) and (iv) will be discussed in Secs.~\ref{sec:balancedS} and~\ref{sec:temperatures}.

Other normalizations have been used in the literature, and it is useful to compare. The most common one keeps $\bxi$ itself~\cite{GibbonsHawking,GT}. It reduces to the flat normalization as $\Lambda\to0$, and it is the analytic continuation of the canonical anti-de Sitter normalization (Sec.~\ref{sec:AdS}). However, $f^2\le f_i^2<1$ throughout the static patch, so $\bxi$ has unit norm nowhere: no observer has $t$ as proper time, and the energy $\bar\E$ is not measured by anyone. Normalizations that depend on the black hole radius are also possible. For example, one can ask which normalization yields the horizon mass $r_b/2$ proposed in~\cite{Padmanabhan}; the answer is $\alpha=(1-3r_b^2/\ell^2)^{-1}$, which diverges at the Nariai limit and corresponds to no distinguished observer. Each of these choices satisfies criterion (iii) for test particles, as we saw in Sec.~\ref{sec:horizons}. Along the static family, all of them are functions of the horizon radius $r_b$ and of $\Lambda$ only, so the corresponding horizon masses are built from horizon data, as required by~\cite{shells}. What distinguishes the Bousso--Hawking normalization (\ref{eq:norm}) is that it is the one for which every statement below has an observer interpretation.

There is one feature of (\ref{eq:norm}) without an asymptotically flat analog: $\xi$ depends on $\mu$ through $f_i$. The unit of energy, in other words, is set by an observer whose position depends on the black hole. Comparing energies between two different spacetimes, for instance before and after a particle is absorbed, therefore requires some care. We shall return to this point in Sec.~\ref{sec:balancedS}.

\subsection{Potential energy and forces}
\label{sec:dSpotential}

\begin{figure}[t]
\centering
\includegraphics[width=\columnwidth]{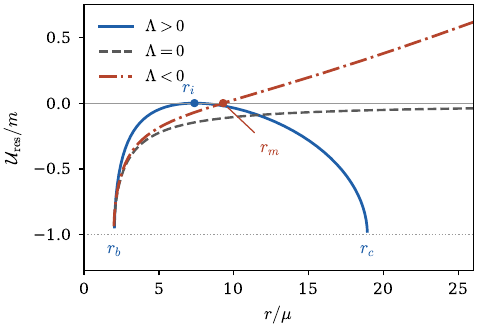}
\caption{Potential energy of a particle at rest, for $\mu/\ell=0.05$ and the three signs of $\Lambda$. For $\Lambda>0$ it vanishes at the geodesic radius $r_i$ and tends to $-m$ at both horizons. For $\Lambda<0$ it vanishes at the radius $r_m$ where the asymptotically normalized Killing field has unit norm, and grows without bound: the potential is confining. The Schwarzschild curve ($\Lambda=0$) tends to zero at infinity.}
\label{fig:lambda}
\end{figure}

For a particle at rest, the total energy is $\E_{\rm res}=mV$ and the potential energy is
\begin{equation}
\U_{\rm res}=m\left[\left(\frac{1-2\mu/r-r^2/\ell^2}{1-3\epsilon}\right)^{1/2}-1\right].
\label{eq:UresdS}
\end{equation}
Let us see whether it satisfies the properties established in~\cite{review} for the Schwarzschild case.
\begin{itemize}
\item[(i)] \emph{Newtonian limit.} When $\mu/r$, $r^2/\ell^2$ and $\epsilon$ are small,
\begin{equation}
\U_{\rm res}\simeq m\left[\Phi(r)-\Phi(r_i)\right],
\label{eq:NewtondS}
\end{equation}
with $\Phi$ the potential (\ref{eq:Phi}). Since $\Phi$ has its maximum at $r_i$, where $\Phi(r_i)=-\tfrac32\epsilon$, the potential energy is the Newtonian one with its zero placed at the top of the potential hill. In the flat case the zero is at infinity, which is also where $\Phi$ is largest.
\item[(ii)] \emph{Sign.} $\U_{\rm res}\le0$, with equality only at $r_i$, and $\U_{\rm res}\to-m$ at both horizons (Fig.~\ref{fig:lambda}). Equivalently, $0<\E_{\rm res}\le m$, so the conserved energy of a static particle is positive wherever it is defined.
\item[(iii)] \emph{Force.} From (\ref{eq:dUds}) and (\ref{eq:accel}),
\begin{equation}
\frac{d\U_{\rm res}}{ds}=V\,ma=\frac{m}{f_i}\left(\frac{\mu}{r^2}-\frac{r}{\ell^2}\right).
\label{eq:forcedS}
\end{equation}
This is the force that an agent sitting at $r_i$ must apply through the rope: the attraction of the black hole minus the cosmic repulsion, rescaled by $1/f_i$. It is positive, the rope pulling outward, for $r<r_i$, and negative for $r>r_i$, where the rope must hold the particle back from being carried away.
\end{itemize}
Thus all three properties survive, with $r_i$ in the place of infinity. As in the flat case, the redshifted force per unit mass tends to the surface gravity at the horizon. Here this happens at both horizons:
\begin{equation}
\begin{gathered}
Va\;\longrightarrow\;\kt_h=\frac{1}{2f_i}\left(\frac{1}{r_h}-\frac{3r_h}{\ell^2}\right)\\
(r\to r_h,\ h=b,c),
\end{gathered}
\label{eq:kappa}
\end{equation}
with $\kt_b>0>\kt_c$. These are the surface gravities of the normalized field (\ref{eq:norm}), $\kt_h=\kappa_h/f_i$, where $\kappa_h=\tfrac12(f^2)'(r_h)$ are those of $\bxi$.

\emph{The Geroch process, in both directions.} An agent at $r_i$ can extract energy from a particle by lowering it towards the black hole, receiving the work $m(1-V)$, which tends to $m$ at the horizon. In de Sitter the same is true in the other direction: by paying out rope towards the cosmological horizon, the agent also receives work $m(1-V)$, now because the cosmic repulsion does the pulling. Let us follow the energy in a simple example. A particle is lowered from $r_i$ to a radius $r<r_i$ and released there. The agent has received $m(1-V(r))$, and the particle falls into the black hole carrying $\E=mV(r)$. The total is $m$, as it should be, independently of $r$. In the limit $r\to r_b$ the whole rest energy has been converted into work at $r_i$. For a body of finite size $b$ this limit cannot be reached, and the area bound (\ref{eq:Bekenstein}) holds at either horizon. Applied to the cosmological horizon, it is the same kind of argument that underlies the entropy bounds for de Sitter space~\cite{BoussoD,CG}.

\subsection{Radial motion and the instability of the geodesic sphere}
\label{sec:dSradial}

For radial geodesics, (\ref{eq:radial}) with $L=0$ becomes
\begin{equation}
\left(\frac{dr}{d\tau}\right)^2=f_i^2\left[\left(\frac{\E}{m}\right)^2-V^2(r)\right],
\label{eq:radialdS}
\end{equation}
so that $V^2$ acts as an effective potential, with a single maximum, equal to one, at $r_i$. The speed of the particle measured by the static observer at $r$ is $v=[1-(m/\E)^2V^2]^{1/2}$. We can follow much of the analysis of the flat case, with the point $r_i$ in the role of infinity.
\begin{itemize}
\item If $\E<m$, the particle is confined either to the black hole side, $r_b<r\le r_{\max}<r_i$, or to the cosmological side, $r_i<r_{\min}\le r<r_c$. The turning points are the roots of $V^2(r)=(\E/m)^2$, that is, of $1-2\mu/r-r^2/\ell^2=(\E/m)^2(1-3\epsilon)$. On the black hole side the particle eventually falls in; on the cosmological side it eventually crosses the cosmological horizon.
\item If $\E=m$, the particle approaches $r_i$ asymptotically. With $\tilde r=r/r_i$, the proper time to reach $r_i$ is
\begin{equation}
\begin{gathered}
\tau=\ell\int_{\tilde r_0}^1\frac{d\tilde r}{\sqrt{-3+2/\tilde r+\tilde r^2}},\\
-3+\frac2{\tilde r}+\tilde r^2=\frac{(\tilde r-1)^2(\tilde r+2)}{\tilde r},
\end{gathered}
\label{eq:tau}
\end{equation}
and the double zero at $\tilde r=1$ makes the integral diverge logarithmically.
\item If $\E>m$, the particle crosses $r_i$ in finite proper time, and ends on the cosmological horizon if moving outward, or on the black hole if moving inward.
\end{itemize}
Setting $\E=m$ in the expression for $v$ gives the \emph{escape speed} measured by a static observer at $r$,
\begin{equation}
v_{\rm esc}(r)=\sqrt{1-V^2(r)}\;\simeq\;\sqrt{2\left[\Phi(r_i)-\Phi(r)\right]},
\label{eq:vesc}
\end{equation}
the speed needed to reach $r_i$, beyond which the particle is lost to the cosmological horizon. It tends to one at both horizons and vanishes at $r_i$. Outside $r_i$, the same expression gives the speed needed to overcome the cosmic repulsion and fall back towards the black hole.

The logarithm in (\ref{eq:tau}) has a simple meaning. Near $r_i$, $f^2\simeq f_i^2-3(r-r_i)^2/\ell^2$, so that (\ref{eq:radialdS}) gives $\delta r\propto e^{\pm\lambda\tau}$ for small displacements, with
\begin{equation}
\lambda=\frac{\sqrt3}{\ell}=\sqrt{\Lambda} .
\label{eq:lambda}
\end{equation}
Note that $\lambda$ is \emph{independent of $\mu$}: the instability of the geodesic sphere is set by the cosmological constant alone. Since $V(r_i)=1$, $\tau$ is also the time of the normalized Killing field. For the observed value $\Lambda\simeq1.1\times10^{-52}\,{\rm m}^{-2}$~\cite{Planck}, the time scale is $1/\sqrt\Lambda\approx10$~Gyr, comparable to the age of the Universe. This marks an important difference with the flat case. Infinity is not a place where an observer can be; $r_i$ is. But an observer cannot simply stay there: she must correct her position on a time scale of order $1/\sqrt\Lambda$. Note finally that every radial timelike geodesic of the static patch, except the unstable static one at $r_i$, eventually leaves through one of the two horizons.

\subsection{Circular orbits and the end of accretion discs}
\label{sec:dScircular}

\begin{figure*}[t]
\centering
\includegraphics[width=0.86\textwidth]{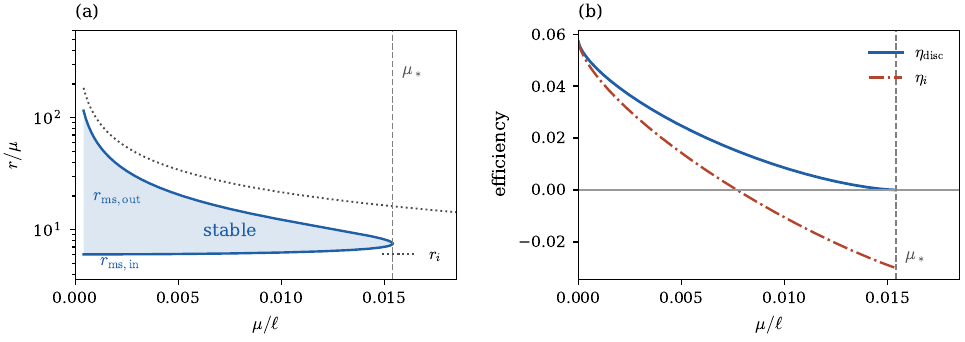}
\caption{Circular orbits in Schwarzschild--de Sitter. (a) Radii of the marginally stable circular orbits, Eq.~(\ref{eq:marginal}). Stable orbits fill the shaded window, which closes at $\mu_\ast=2\sqrt3\,\ell/225$; the dotted line is $r_i$, where circular orbits end. (b) The normalization-independent disc efficiency $\eta_{\rm disc}$ and the efficiency $\eta_i$ relative to rest at $r_i$. Both start from the Schwarzschild value $1-2\sqrt2/3$.}
\label{fig:orbits}
\end{figure*}

The circular orbits (\ref{eq:circular}) exist for $3\mu<r<r_i$. As $r\to r_i$, $L\to0$ and $\E\to m$, so the geodesic static observer is the end point of the family of circular orbits. This is yet another way in which $r_i$ plays the role of infinity, where circular orbits of ever larger radius approach rest. Their stability is governed by (\ref{eq:marginal}), which for $\Lambda>0$ has two roots when $\mu$ is small (Appendix~\ref{app:orbits}):
\begin{equation}
\begin{aligned}
r_{\rm ms,in}&\simeq6\mu\left(1+324\,\frac{\mu^2}{\ell^2}\right),\\
r_{\rm ms,out}&\simeq\left(\frac{\mu\ell^2}{4}\right)^{1/3}=4^{-1/3}r_i\approx0.63\,r_i .
\end{aligned}
\label{eq:msdS}
\end{equation}
Stable circular orbits fill the window $r_{\rm ms,in}<r<r_{\rm ms,out}$. The two edges have different origins. The innermost stable orbit is the relativistic one of Schwarzschild, slightly displaced outward by $\Lambda$. The outermost one, on the other hand, is Newtonian~\cite{Boonserm}: it is precisely where the epicyclic frequency (\ref{eq:epicyclic}) vanishes, so that the cosmic repulsion, which grows linearly with $r$, overcomes the restoring effect of the central mass on a perturbed orbit. The window closes when the two edges merge, at $r=15\mu/2$, which happens for
\begin{equation}
\mu=\mu_\ast\equiv\frac{2\sqrt3}{225}\,\ell\approx0.0154\,\ell\qquad\left(\Lambda\mu_\ast^2=\frac{4}{5625}\right),
\label{eq:mustar}
\end{equation}
well below the Nariai value $\ell/\sqrt{27}\approx0.19\,\ell$ (Fig.~\ref{fig:orbits}a). This value was found by Stuchl\'ik and collaborators~\cite{StuchlikHledik,StuchlikSlany,Rezzolla}, and the astrophysical scale of $r_{\rm ms,out}$, comparable to the spacing between galaxies for galactic masses and to the size of clusters for cluster masses, was discussed in~\cite{Boonserm}. What the energetic point of view adds is the following. Black holes with $\mu_\ast<\mu<\ell/\sqrt{27}$, whose horizon radius exceeds about $3\%$ of $\ell$, admit no stable circular orbits at all, and therefore cannot support thin Keplerian accretion discs.

Along the family of circular orbits, $\E$ has a minimum at $r_{\rm ms,in}$ and a maximum at $r_{\rm ms,out}$. To first order in $\epsilon$ (Appendix~\ref{app:orbits}),
\begin{equation}
\begin{aligned}
\frac{\E_{\rm in}}{m}&\simeq\frac{2\sqrt2}{3}\left(1+\frac32\epsilon\right),\\
\frac{\E_{\rm out}}{m}&\simeq1+\frac32\left(1-2^{-1/3}\right)\epsilon .
\end{aligned}
\label{eq:Eorbits}
\end{equation}
There is a surprise here: the outermost stable orbit has \emph{more} total energy than a particle at rest at $r_i$. Beyond it the circular orbits are unstable, and their energy decreases back to $m$ at $r_i$. The flat-space notion of efficiency, the energy released by matter that starts at rest at infinity and ends on the innermost stable orbit, therefore has two possible generalizations. Relative to rest at $r_i$,
\begin{equation}
\eta_i=1-\frac{\E_{\rm in}}{m}\simeq1-\frac{2\sqrt2}3-\sqrt2\,\epsilon ,
\end{equation}
which becomes negative for $\mu\gtrsim0.0077\,\ell$. Alternatively, the fraction of its energy radiated by matter that drifts through the whole sequence of stable orbits is
\begin{equation}
\eta_{\rm disc}=1-\frac{\E_{\rm in}}{\E_{\rm out}}\simeq1-\frac{2\sqrt2}3-2^{1/6}\,\epsilon .
\label{eq:etadisc}
\end{equation}
Being a ratio of two energies, $\eta_{\rm disc}$ is independent of the normalization of $\xi$, and it is the more physical of the two. It vanishes exactly at $\mu_\ast$ (Fig.~\ref{fig:orbits}b).

How large are these effects? In ordinary units $\epsilon\approx4.3\times10^{-16}\,(M/\Msun)^{2/3}$, so the corrections to the inner edge and to the efficiencies are utterly negligible for astrophysical black holes, about $4\times10^{-10}$ even for $M=10^9\Msun$. The outer edge (\ref{eq:msdS}), however, scales as $M^{1/3}$ and is not small; we return to it in Sec.~\ref{sec:cosmo}. In the early Universe the situation is different. During inflation the de Sitter radius is the Hubble radius, $\ell=H_{\rm inf}^{-1}$, and black holes whose size is a few per cent of it lie beyond $\mu_\ast$. This includes the near-Nariai black holes produced by pair creation during inflation~\cite{BoussoHawking}, which therefore cannot host Keplerian discs.

\subsection{Absorption by the horizons and global energy balance}
\label{sec:balancedS}

Let us now consider what happens when the particle crosses one of the horizons. With the normalized field, the physical process first law (\ref{eq:ppfl}) at the black hole horizon reads
\begin{equation}
\frac{\kt_b}{8\pi}\,\delta A_b=\E .
\label{eq:ppfldS}
\end{equation}
The horizon mass of~\cite{CG} is obtained by integrating $\delta M^b_\Delta=\kt_b\,\delta A_b/8\pi$ along the static family, starting from $M^b_\Delta=0$ at $r_b=0$. Along that family $\mu=\tfrac12r_b(1-r_b^2/\ell^2)$, so that $r_b\kappa_b=d\mu/dr_b$, and the integral takes a transparent form (Appendix~\ref{app:mass}):
\begin{equation}
\begin{aligned}
M^b_\Delta(\mu)&=\int_0^{\mu}\frac{d\mu'}{\sqrt{1-3(\mu'/\ell)^{2/3}}}\\
&=\frac{\ell}{2\sqrt3}\arcsin\sqrt{3\epsilon}-\frac{\ell}{2}\sqrt{\epsilon(1-3\epsilon)}\\
&=\mu\left[1+\frac{9}{10}\epsilon+\frac{81}{56}\epsilon^2+\dots\right].
\end{aligned}
\label{eq:Mb}
\end{equation}
For small black holes $M^b_\Delta\simeq\mu$, as one would expect, since near a small black hole the geometry is close to Schwarzschild. In general, however, $M^b_\Delta>\mu$, and at the Nariai limit it reaches $\pi\ell\sqrt3/12$. Comparing (\ref{eq:ppfldS}) with the definition of $M^b_\Delta$, we find
\begin{equation}
\delta M^b_\Delta=\E :
\label{eq:dMb}
\end{equation}
the horizon mass increases by exactly the total conserved energy of the particle, just as in the flat case. In terms of the mass parameter, $\delta\mu=f_i\E=\bar\E$, the energy defined with the unnormalized field, and the integrand $1/f_i$ in (\ref{eq:Mb}) converts it back. In the example of Sec.~\ref{sec:dSpotential}, the black hole gains $mV(r)$ and the agent at $r_i$ gains $m(1-V(r))$. When the particle is released at the horizon, the black hole gains nothing, and its area does not change.

What plays the role of the ADM energy? Following~\cite{CG}, it is the energy $E^c_\Delta$ associated with the cosmological horizon. The Hamiltonian of the region between the two horizons is $H=E^c_\Delta-E^b_\Delta$, and it is constant on the static family. Assigning zero energy to empty de Sitter space, it vanishes, so that $E^c_\Delta(r_c(\mu))=M^b_\Delta(\mu)$. In~\cite{CG} the cosmological horizon is also assigned a \emph{mass}, defined through the first law with the normalized surface gravity, $\delta M^c_\Delta=|\kt_c|\,\delta A_c/8\pi=-\delta E^c_\Delta$. Mass and energy therefore differ by a constant, $M^c_\Delta=M_0-E^c_\Delta$, where
\[
M_0=\frac{\pi\ell}{2\sqrt3}=\frac{\pi}{2\sqrt\Lambda}
\]
is the mass of the cosmological horizon of empty de Sitter space, whose energy vanishes. The constant is fixed in~\cite{CG} by requiring that the masses of the two horizons coincide at the Nariai limit, where each equals $M_0/2=\pi\ell\sqrt3/12$; along the static family, $M^b_\Delta+M^c_\Delta=M_0$. Now place between the horizons a thin spherical shell of test matter with total energy $\E$.\footnote{A shell rather than a point particle is used only to be able to invoke Birkhoff's theorem. For a point particle the conclusion holds to the same (first) order.} By Birkhoff's theorem, the region between the shell and $r_c$ is Schwarzschild--de Sitter with mass parameter $\mu+f_i\E$. To first order,
\begin{equation}
E^c_\Delta-E^b_\Delta=M^b_\Delta(\mu+f_i\E)-M^b_\Delta(\mu)=\E ,
\label{eq:HdS}
\end{equation}
which is the precise analog of $M_{\rm ADM}=M_h+\E$. Note that each horizon energy is evaluated with its own horizon data: $E^b_\Delta$ with $r_b$, through $\mu$, and $E^c_\Delta$ with $r_c$, through $\mu+f_i\E$. This is the de Sitter counterpart of the principle, established with thin shells in the asymptotically flat case~\cite{shells}, that the energy of a horizon must be fixed by horizon data alone. There are now two ways for the shell to leave the static patch:
\begin{itemize}
\item \emph{Into the black hole.} $E^b_\Delta$ increases by $\E$, Eq.~(\ref{eq:dMb}), while $E^c_\Delta$ is unchanged, and $H\to0$.
\item \emph{Across the cosmological horizon.} The interior returns to the configuration with parameter $\mu$, so $E^c_\Delta$ decreases by $\E$. The cosmological horizon mass, $M^c_\Delta=M_0-E^c_\Delta$, increases by the same amount; again $H\to0$.
\end{itemize}
In either case energy is conserved globally, with $\E$ as the energy of the particle and the observers at $r_i$ providing the common unit for the particle and for both horizons.

Let us return now to the subtlety noted in Sec.~\ref{sec:dSnorm}. Since $\xi$ depends on $\mu$, absorbing the particle moves the geodesic sphere, $\delta r_i/r_i=\delta\mu/3\mu$, and changes the unit of time through $\delta f_i$. For a test particle these are second-order effects, which do not affect (\ref{eq:dMb}) or (\ref{eq:HdS}). Along the static family, they are precisely what the integrand $1/f_i(\mu')$ in (\ref{eq:Mb}) accounts for: the horizon mass is built up by adding, at each stage, the energy measured by the geodesic observers of that stage. This is a genuinely new feature of the de Sitter case, with no analog in the asymptotically flat or anti-de Sitter ones, where the reference observers do not move as the black hole grows.

\subsection{Temperatures and the instability rate}
\label{sec:temperatures}

With the normalized field, the Hawking temperatures of the two horizons are
\begin{equation}
T_b=\frac{\kt_b}{2\pi},\qquad T_c=\frac{|\kt_c|}{2\pi}.
\end{equation}
Because $V(r_i)=1$, these are the temperatures actually measured by the geodesic observers~\cite{BoussoHawking,CG}. Static observers elsewhere measure the Tolman values $T/V(r)$~\cite{Tolman}. By contrast, the temperatures $\kappa_h/2\pi$ defined with $\bxi$ are measured by no static observer. Criterion (iv) of Sec.~\ref{sec:normalization} therefore singles out (\ref{eq:norm}) as well. For small black holes,
\begin{equation}
T_b\simeq\frac{1}{8\pi\mu}\left(1+\frac32\epsilon\right),\qquad T_c\simeq\frac{1}{2\pi\ell},
\end{equation}
which reproduce the Hawking and Gibbons--Hawking~\cite{GibbonsHawking} values as $\epsilon\to0$.

Both normalized temperatures tend to $\sqrt\Lambda/2\pi$ at the Nariai limit, whereas those computed with $\bxi$ vanish there; this was already noted by Bousso and Hawking~\cite{BoussoHawking,BoussoHawking2} (see also~\cite{LiMaMa}). We now show that, for every $\mu$, the instability rate (\ref{eq:lambda}) lies between them. Consider the function
\begin{equation}
Q(r)\equiv V^2\left(a^2+\Lambda\right)=\frac{1}{f_i^2}\left[\frac14\big((f^2)'\big)^2+\frac{3}{\ell^2}f^2\right],
\label{eq:Q}
\end{equation}
defined on the static patch, with $a$ the acceleration (\ref{eq:accel}) of the static observers. At either horizon $Va\to\kt_h$ and $V\to0$, so $Q\to\kt_h^2$. At $r_i$, $a=0$ and $V=1$, so $Q=\Lambda=\lambda^2$. Its derivative is (Appendix~\ref{app:mass})
\begin{equation}
\frac{dQ}{dr}=-\frac{4}{\ell^4f_i^2\,r^5}\left(r^3-r_i^3\right)^2\le0 ,
\label{eq:dQ}
\end{equation}
so $Q$ decreases strictly across the static patch, with a single stationary point at $r_i$. Therefore $\kt_c^2<\Lambda<\kt_b^2$, that is,
\begin{equation}
2\pi T_c\;<\;\lambda=\sqrt\Lambda\;<\;2\pi T_b ,
\label{eq:Tbound}
\end{equation}
with equality only in the Nariai limit, where the static patch shrinks to $r_i$. Physically, the geodesic observer sits between a hotter black hole and a colder cosmological horizon. The black hole therefore radiates net energy into the cosmological horizon, and thermal equilibrium is reached only at the Nariai limit~\cite{BoussoHawking2}.

The upper bound in (\ref{eq:Tbound}) is reminiscent of the bound $\lambda\le2\pi T$ on Lyapunov exponents proposed by Maldacena, Shenker and Stanford~\cite{MSS}. Hashimoto and Tanahashi showed that particles held at an unstable equilibrium close to a black hole horizon have a universal Lyapunov exponent set by the surface gravity, consistent with that bound~\cite{HashimotoTanahashi}. Here the unstable equilibrium is the geodesic sphere, held by no external force and far from either horizon, and the rate it defines is bounded above by the black hole temperature but below by that of the cosmological horizon. Whether this has a deeper meaning for the thermodynamics of the static patch~\cite{BanihashemiJacobson} is a question we leave open.

\subsection{Cosmological implications}
\label{sec:cosmo}

Let us now restore units. The geodesic radius is
\begin{equation}
\begin{aligned}
r_i=\left(\frac{3GM}{\Lambda c^2}\right)^{1/3}&\approx111\,{\rm pc}\left(\frac{M}{\Msun}\right)^{1/3}\\
&\approx1.11\,{\rm Mpc}\left(\frac{M}{10^{12}\Msun}\right)^{1/3},
\end{aligned}
\label{eq:riunits}
\end{equation}
for $\Lambda\simeq1.1\times10^{-52}\,{\rm m}^{-2}$. Since (\ref{eq:Kottler}) describes the exterior of any spherical body, these results apply to stars, galaxies and clusters as well as to black holes. Two statements about bound motion follow directly from what we have seen.

First, $r_i$ bounds the apocenter of every bound geodesic. At an apocenter $r_{\max}$ the radial velocity vanishes and the radial acceleration is inward, which by (\ref{eq:radial}) requires $W_L'(r_{\max})>0$. But for $r\ge r_i$ both factors in $W_L=f^2(1+L^2/m^2r^2)$ are non-increasing, and at least one of them is decreasing, since $(f^2)'<0$ for $r>r_i$. Hence $W_L'<0$ there, and every apocenter lies strictly inside $r_i$; the only exception is the unstable static orbit at $r_i$ itself. In cosmological language, no structure of mass $M$ can have a turnaround radius larger than $r_i$.

Second, by (\ref{eq:msdS}), no stable circular test orbit exists beyond $r_{\rm ms,out}\approx0.63\,r_i$.

The radius $r_i$ has appeared in cosmology in several guises. Pavlidou and Tomaras proposed it as the maximum turnaround radius of a structure of mass $M$, and showed that it provides a test of $\Lambda$CDM that is independent of the cosmic epoch and of the nature of dark matter~\cite{Pavlidou}. It was derived in a relativistic cosmological setting using the Hawking--Hayward quasi-local mass~\cite{Faraoni}. And it coincides with the zero-gravity radius $(3M/8\pi\rho_\Lambda)^{1/3}$, with $\rho_\Lambda=\Lambda/8\pi$, used by Chernin and collaborators to estimate the masses of nearby groups~\cite{Chernin}. The present analysis characterizes the same radius energetically. It is where the conserved energy of a static particle reaches its maximum, $\E_{\rm res}=m$, and the potential energy vanishes, and $m(1-V(r))$ is the work needed to bring a particle at rest at $r$ to it. It also adds the dynamical statement that the zero-gravity sphere is unstable, on the time scale $1/\sqrt\Lambda\approx10$~Gyr, whatever the mass of the structure. Table~\ref{tab:scales} collects some representative values.

\begin{table}[t]
\centering\small
\setlength{\tabcolsep}{4pt}
\begin{tabular}{lccc}
\toprule
System & $M/\Msun$ & $r_i$ & $r_{\rm ms,out}$\\
\midrule
Sun & $1$ & $111$ pc & $70$ pc\\
Sgr A$^\ast$ & $4.3\times10^{6}$ & $18$ kpc & $11$ kpc\\
Milky Way & $10^{12}$ & $1.1$ Mpc & $0.70$ Mpc\\
Local Group & $3.5\times10^{12}$ & $1.7$ Mpc & $1.1$ Mpc\\
Rich cluster & $10^{15}$ & $11$ Mpc & $7.0$ Mpc\\
\bottomrule
\end{tabular}
\caption{Geodesic (zero-gravity, maximum turnaround) radius and outer edge of stable circular orbits, for $\Lambda=1.1\times10^{-52}\,{\rm m}^{-2}$. The values for the Sun and Sgr A$^\ast$ are formal, since at those radii the gravitational field is dominated by the rest of the Galaxy, and only the enclosed mass is relevant.}
\label{tab:scales}
\end{table}

The Local Group provides the cleanest test. Andromeda, at about $0.77$~Mpc, is not a test particle, and the relevant mass is that of the whole group. It has been estimated as $M\approx2.3\times10^{12}\Msun$ from the kinematics of nearby galaxies~\cite{Penarrubia} and as $M\approx(3.2$--$3.7)\times10^{12}\Msun$ with the zero-gravity method~\cite{Chernin}. For this range $r_i\approx1.5$--$1.7$~Mpc. The Milky Way--Andromeda pair lies well inside its zero-gravity sphere, consistent with the two galaxies approaching each other. So does the observed zero-velocity radius of the group, $r_0\approx1$~Mpc~\cite{Penarrubia}, as the apocenter bound requires. The value of $r_i$ is also comparable to the radius, $1.1$--$1.6$~Mpc, at which~\cite{Chernin} locate the transition between the bound group and the outflow of the surrounding dwarf galaxies. More generally, the turnaround bound has been confronted with observations of galaxy groups. A violation was claimed for NGC~5353/4, though at low statistical significance~\cite{LeeKimRey}. Masses of about $10^{13}\Msun$ have been identified as the most promising scale for such tests~\cite{Tanoglidis}, while extracting the turnaround radius of an individual cluster remains difficult~\cite{Triantafyllou}. A word of caution is in order. Real structures are neither spherical nor point-like, their mass is dominated by extended dark matter halos, and their members have peculiar motions. The statements above apply strictly to test particles outside a spherical mass distribution, and should be taken as idealizations.

Finally, let us look at the far future. As $\Lambda$ comes to dominate, each gravitationally bound structure will end up isolated in its own static patch, with a cosmological horizon at $r_c\simeq\ell\approx5.4$~Gpc. The Schwarzschild--de Sitter geometry, and the energetics developed here, will then be the natural idealization of its exterior. In that setting the total energy that a cosmological horizon can enclose is bounded by its value at the Nariai limit~\cite{CG}, $E^c_{\max}=\pi\ell\sqrt3/12=\pi/(4\sqrt\Lambda)$, that is, $M_0/2$. In ordinary units this is about $5\times10^{22}\Msun$, of the same order as the mass-energy in the present Hubble volume, $c^3/(2GH_0)$, as dimensional analysis suggests.

\section{Anti-de Sitter black holes (\texorpdfstring{$\Lambda<0$}{Lambda<0})}
\label{sec:AdS}

\subsection{Geometry}

For $\Lambda<0$,
\begin{equation}
f^2=1-\frac{2\mu}{r}+\frac{r^2}{\ell^2},
\label{eq:SAdS}
\end{equation}
with a single horizon at $r_h$, the positive root of $r_h+r_h^3/\ell^2=2\mu$. The static region $r>r_h$ extends all the way to a timelike conformal boundary at $r\to\infty$, near which
\begin{equation}
ds^2\simeq\frac{r^2}{\ell^2}\left(-dt^2+\ell^2d\Omega^2\right)+\frac{\ell^2}{r^2}\,dr^2 .
\end{equation}
The boundary has the conformal geometry of $\mathbb R\times S^2$, and the static Killing field $\bxi$ generates its time translations.

\subsection{Normalization}
\label{sec:AdSnorm}

Can we follow the strategy of the de Sitter case? From (\ref{eq:accel}), the acceleration of the static observers is
\begin{equation}
a=\frac1f\left(\frac{\mu}{r^2}+\frac{r}{\ell^2}\right)>0 .
\end{equation}
It never vanishes: the attraction of the black hole and the confining effect of a negative cosmological constant point in the same direction, and \emph{no static observer is in free fall}. The strategy of Sec.~\ref{sec:dS} is not available.

The normalization is instead fixed at the boundary. The Killing field $\bxi=\partial/\partial t$ is the one whose conserved charges realize the anti-de Sitter algebra with the standard structure constants~\cite{HT,AM,AD}. With this normalization, the conserved charge of the Kottler--anti-de Sitter solution is exactly $\mu$~\cite{AM,HT}. In the holographic context, this is the energy conjugate to the time of the boundary theory on $\mathbb R\times S^2$~\cite{Maldacena,Witten}. We therefore take
\begin{equation}
\xi^a=\bxi^a,\qquad V=f .
\label{eq:normAdS}
\end{equation}
How does this choice fare with respect to our criteria? Criterion (ii) is satisfied. In pure anti-de Sitter space, $\mu=0$, the static observer at the centre $r=0$ is geodesic and has $V=1$, so (\ref{eq:normAdS}) is the normalization defined by that inertial observer. As $\Lambda\to0$ the asymptotically flat normalization is recovered. For $\mu>0$ the centre is replaced by the black hole, and the reference observers sit at
\begin{equation}
r_m=(2\mu\ell^2)^{1/3},
\label{eq:rm}
\end{equation}
which recedes to infinity as $\ell\to\infty$. These observers are accelerated, and their location, unlike that of $r_i$ for $\Lambda>0$, depends on the normalization rather than being invariantly defined. Criterion (i) is therefore only partially satisfied. The observer interpretation is supplied by the boundary symmetries rather than by an inertial observer in the bulk.

The two signs of $\Lambda$ are thus complementary. De Sitter space has an invariantly defined geodesic static observer but no canonical asymptotic normalization; anti-de Sitter space has a canonical asymptotic normalization but no geodesic static observer. It is amusing to note that, under the continuation $\ell^2\to-\ell^2$, the normalization (\ref{eq:normAdS}) goes over into the unnormalized $\bxi$ of de Sitter, the choice made in Euclidean treatments~\cite{GT}. The Bousso--Hawking normalization, on the other hand, has no anti-de Sitter counterpart, since there is no geodesic static observer to normalize to. A different but related point of view arises when $\Lambda$ is allowed to vary. The parameter $\mu$ is then naturally interpreted as the enthalpy of the spacetime, with $-\Lambda/8\pi$ in the role of a pressure~\cite{KRT}. At fixed $\Lambda$, as here, this does not affect the energetics of test particles.

\subsection{Potential energy: confinement}

For a particle at rest, $\E_{\rm res}=mf$ and
\begin{equation}
\U_{\rm res}=m\,(f-1)\simeq m\,\Phi(r),\qquad \Phi(r)=-\frac{\mu}{r}+\frac{r^2}{2\ell^2},
\label{eq:PhiAdS}
\end{equation}
in the weak field regime. This is the Newtonian potential of a point mass in an isotropic harmonic trap, with the conventional zero for each term: at infinity for the point mass, and at the centre for the trap. In this sense the asymptotic normalization corresponds to the natural Newtonian conventions. The potential energy is negative for $r<r_m$, vanishes at $r_m$, and grows without bound towards the boundary (Fig.~\ref{fig:lambda}). The force needed to hold the particle in place,
\begin{equation}
\frac{d\U_{\rm res}}{ds}=V\,ma=m\left(\frac{\mu}{r^2}+\frac{r}{\ell^2}\right),
\label{eq:forceAdS}
\end{equation}
is attractive everywhere. Of the properties of Sec.~\ref{sec:dSpotential}, the Newtonian limit (i) and the force (iii) survive, while (ii) does not: $\U_{\rm res}$ is bounded below by $-m$ but not above. Nevertheless, $\E_{\rm res}>0$ wherever $\xi$ is timelike.

The Geroch process takes a slightly different form. A particle at rest at $r_0>r_m$ has $\E_{\rm res}=mf(r_0)>m$: lifting it there against the confining potential required work, which is now stored as potential energy. Lowering it quasi-statically to the horizon extracts, in units of $\xi$, the whole of $\E_{\rm res}$, which is more than its rest energy. There is no contradiction, since the excess is just the work invested in lifting it. As before, the area bound (\ref{eq:Bekenstein}) holds.

\subsection{Radial motion}

For radial geodesics
\begin{equation}
\left(\frac{dr}{d\tau}\right)^2=\left(\frac{\E}{m}\right)^2-f^2(r).
\label{eq:radialAdS}
\end{equation}
Since $f^2\to\infty$ at the boundary, \emph{every} massive particle has a turning point, at $f^2(r_{\max})=(\E/m)^2$. For $r_{\max}\gg\mu$ this gives $r_{\max}\simeq\ell\sqrt{(\E/m)^2-1}$. No massive particle reaches the boundary, and every radial timelike geodesic ends in the black hole. This is in contrast with both $\Lambda\ge0$ cases: there is no escape. Massless particles, on the other hand, do reach the boundary in a finite time $t$, and whether they return depends on the boundary conditions imposed there.

In pure anti-de Sitter space, (\ref{eq:radialAdS}) describes exactly harmonic motion,
\begin{equation}
r(\tau)=\ell\sqrt{(\E/m)^2-1}\;\sin(\tau/\ell).
\end{equation}
A particle launched from the centre returns to it after $\Delta\tau=\Delta t=\pi\ell$, independently of its energy. Like the instability rate (\ref{eq:lambda}) for $\Lambda>0$, this time scale is set by $\Lambda$ alone.

\subsection{Circular orbits}

\begin{figure}[t]
\centering
\includegraphics[width=0.95\columnwidth]{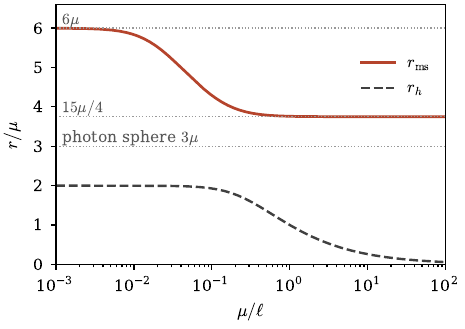}
\caption{Schwarzschild--anti-de Sitter: radius of the innermost stable circular orbit, $r_{\rm ms}$, and of the horizon, $r_h$, in units of $\mu$, as functions of $\mu/\ell$. The innermost stable orbit moves inward from $6\mu$ to $15\mu/4$, always outside the photon sphere at $3\mu$. There is no outer edge.}
\label{fig:ads}
\end{figure}

Circular orbits (\ref{eq:circular}) now exist for all $r>3\mu$, out to the boundary, and their energy grows as $\E/m\simeq r^2/\ell^2$ at large $r$. For $\Lambda<0$ the marginal stability condition (\ref{eq:marginal}) becomes
\begin{equation}
\frac{1}{\ell^2}=\frac{\mu\,(6\mu-r)}{r^3(4r-15\mu)} ,
\label{eq:marginalAdS}
\end{equation}
whose right-hand side is positive only for $15\mu/4<r<6\mu$, where it decreases monotonically from infinity to zero. There is therefore exactly one root, and the innermost stable circular orbit moves \emph{inward} (Fig.~\ref{fig:ads}):
\begin{equation}
\begin{aligned}
r_{\rm ms}&\simeq6\mu\left(1-324\,\frac{\mu^2}{\ell^2}\right)&&(\mu\ll\ell),\\
r_{\rm ms}&\to\frac{15\mu}{4}&&(\mu\gg\ell).
\end{aligned}
\label{eq:msAdS}
\end{equation}
There is no outer edge: all circular orbits beyond $r_{\rm ms}$ are stable. Both features have a simple interpretation. The epicyclic frequency (\ref{eq:epicyclic}) is now positive everywhere, so the confining potential only adds to the restoring force on a perturbed orbit. Close to the black hole this extra stiffness allows stable orbits slightly inside $6\mu$. The limit $15\mu/4$ for large black holes is again relativistic. It lies outside both the photon sphere at $3\mu$ and the horizon, which for $\mu\gg\ell$ is at $r_h\simeq(2\mu\ell^2)^{1/3}\ll\mu$.

The energetics of accretion is also different. Because $\E$ grows without bound along the family of circular orbits, there is no state analogous to rest at infinity. The energy released by matter spiralling in therefore depends on where it starts, rather than being a universal fraction of its rest mass.

\subsection{Absorption, horizon mass and temperature}

The surface gravity of the field (\ref{eq:normAdS}) is $\kappa=\tfrac12(1/r_h+3r_h/\ell^2)$. Integrating the first law along the static family from $r_h=0$ gives
\begin{equation}
M_h=\int_0^{r_h}r\kappa\,dr=\frac{r_h}{2}\left(1+\frac{r_h^2}{\ell^2}\right)=\mu .
\label{eq:MhAdS}
\end{equation}
The horizon mass coincides with the asymptotic charge, just as horizon and ADM masses coincide in the flat case~\cite{IH}. By (\ref{eq:balance}), $\delta M_h=\E$ for absorbed test matter. For a shell of energy $\E$ outside the horizon, the charge at the boundary is $\mu+\E=M_h+\E$. After absorption the black hole has $M_h'=M_h+\E$, equal to the same charge. Energy is conserved globally, with the asymptotic charge in the role of the ADM mass. Since no massive particle can reach the boundary, the black hole is the only sink for massive test matter.

The temperature $T=\kappa/2\pi$ is the one measured by the reference observers at $r_m$. Other static observers measure the Tolman value $T/f$, which vanishes at the boundary. This is why large anti-de Sitter black holes can be in stable equilibrium with their own radiation. $T$ has a minimum, $\sqrt3/(2\pi\ell)=\sqrt{|\Lambda|}/2\pi$, at $r_h=\ell/\sqrt3$, and above it the heat capacity is positive~\cite{HawkingPage}.

\section{Local observers and the Tolman factor}
\label{sec:local}

So far we have measured energies with respect to a single family of reference observers. One might instead want to describe the energetics from the point of view of a static observer close to the horizon, as proposed in~\cite{GhoshPerez}. Such an observer assigns to an infalling particle the GKE $E=\E/V$, and to the horizon an effective surface gravity $\bar\kappa=\kappa/V$, equal to the Tolman-blueshifted temperature times $2\pi$. The resulting local first law, $\delta\tilde M=\bar\kappa\,\delta A/8\pi$ with $\delta\tilde M=\E/V$, describes exactly the same change of area,
\begin{equation}
\frac{\delta\tilde M}{\bar\kappa}=\frac{\delta M_\Delta}{\kappa}=\frac{\delta A}{8\pi},
\end{equation}
and assigns the same entropy $A/4$ to the horizon. What it gives up is global energy balance: the rescaling by $1/V$ depends on the position of the observer, and the energy measured locally cannot be compared with the energy assigned to the outer boundary~\cite{review}.

None of this depends on the sign of $\Lambda$. With $\Lambda>0$ there is one novelty: local observers can sit close to either horizon. An observer near the cosmological horizon describes matter leaving the static patch with the factor $1/V$ evaluated there, and obtains a local first law for the cosmological horizon. The two local descriptions, near $r_b$ and near $r_c$, use different and position-dependent units. Only the reference observers at $r_i$ provide a common unit for both horizons and for the particle.

\section{Discussion}
\label{sec:discussion}

\begin{table*}[t]
\centering
\small
\renewcommand{\arraystretch}{1.25}
\begin{tabular}{>{\raggedright\arraybackslash}p{3.3cm}>{\raggedright\arraybackslash}p{3.6cm}>{\raggedright\arraybackslash}p{3.0cm}>{\raggedright\arraybackslash}p{3.6cm}}
\toprule
 & $\Lambda<0$ & $\Lambda=0$ & $\Lambda>0$\\
\midrule
Reference observer ($V=1$) & static at $r_m=(2\mu\ell^2)^{1/3}$, accelerated & static at infinity, inertial & static at $r_i=(\mu\ell^2)^{1/3}$, geodesic \\
Normalization fixed by & asymptotic symmetries & asymptotic flatness & geodesic static observer \\
Range of $V$ & $(0,\infty)$ & $(0,1)$ & $(0,1]$ \\
$\U_{\rm res}$ & $>-m$, unbounded above & $\in(-m,0)$ & $\in(-m,0]$ \\
Massive particles & always turn back & escape if $\E\ge m$ & cross $r_i$ if $\E>m$ \\
Stable circular orbits & $r>r_{\rm ms}$, with $15\mu/4<r_{\rm ms}<6\mu$ & $r>6\mu$ & $r_{\rm ms,in}<r<r_{\rm ms,out}$; none if $\mu>\mu_\ast$ \\
Horizon mass & $\mu$ & $\mu$ & $M^b_\Delta(\mu)>\mu$, Eq.~(\ref{eq:Mb}) \\
Global balance & boundary charge $=M_h+\E$ & $M_{\rm ADM}=M_h+\E$ & $E^c_\Delta=M^b_\Delta+\E$ \\
\bottomrule
\end{tabular}
\caption{Energetics of test particles in the Kottler family for the three signs of $\Lambda$.}
\label{tab:compare}
\end{table*}

In this paper we have considered test particles on static black hole spacetimes with a cosmological constant, and asked what replaces the inertial observers at infinity of the asymptotically flat case. Table~\ref{tab:compare} summarizes the comparison between the three signs of $\Lambda$. Let us end with some remarks.
\begin{enumerate}
\item \emph{What is universal.} For every sign of $\Lambda$, the conserved energy $\E=VE$ splits into kinetic and potential parts in the same way, the potential energy of a particle at rest generates the force needed to hold it, and the area change produced by absorbed matter is independent of the normalization. In particular, the Bekenstein bound (\ref{eq:Bekenstein}) holds at every horizon.
\item \emph{What selects the normalization.} For test particles, global conservation of energy holds for every constant normalization, provided the horizon mass is defined with the same Killing field as the energy of the particle, Eq.~(\ref{eq:balance}). At that level the requirement emphasized in~\cite{review} is necessary but not sufficient. Beyond the test limit it becomes restrictive. As shown with thin shells in~\cite{shells}, exact balance for finite processes fixes the horizon mass as a function of horizon data alone, and excludes normalizations inherited from distant observers. The two results fit together. The horizon data fix the form of the horizon mass, and the reference observers fix the unit in which the energy of matter, and therefore the horizon mass, is measured. With a cosmological constant both requirements can be met. The horizon masses used here, $M^b_\Delta(r_b)$ for $\Lambda>0$ and $\mu(r_h)$ for $\Lambda<0$, are functions of horizon data and $\Lambda$ only, and the unit is set by the geodesic observers at $r_i$ or by the asymptotic symmetries.
\item \emph{De Sitter.} For $\Lambda>0$ the geodesic static sphere at $r_i=(3\mu/\Lambda)^{1/3}$ takes over every role of infinity. It normalizes the energy and is the zero of the potential energy, the separatrix of radial motion and the end point of circular orbits; the horizon masses and temperatures are those it assigns. That this radius is also the maximum turnaround radius used to test $\Lambda$CDM~\cite{Pavlidou,Faraoni,Chernin} connects the energetics of black holes with the largest bound structures in the Universe. Our analysis adds to that picture an energetic characterization of $r_i$, the bound on the apocenter of every bound orbit, and the instability of the zero-gravity sphere on the time scale $1/\sqrt\Lambda\approx10$~Gyr for any mass. The inequality $2\pi T_c<\sqrt\Lambda<2\pi T_b$ ties this instability rate to the thermodynamics of the two horizons.
\item \emph{Anti-de Sitter.} For $\Lambda<0$ the boundary provides the normalization, and the price is that the reference observers are accelerated. In exchange, the horizon mass is simply $\mu$, as in the flat case, and the confining potential makes the black hole the only sink for massive matter.
\item \emph{A solution-dependent unit of energy.} In de Sitter, the reference observers move as the black hole grows. To first order in the energy of a test particle this does not affect the energy balance, and along the static family it is precisely what the horizon mass (\ref{eq:Mb}) accounts for. Beyond the test particle approximation, thin shells in Schwarzschild--de Sitter would allow one to test this exactly, along the lines of~\cite{shells}. In fully dynamical situations, the isolated horizon first law should be replaced by the balance laws of dynamical horizons~\cite{AK}.
\item \emph{Open questions.} We have restricted ourselves to static, spherically symmetric backgrounds. For rotating black holes with $\Lambda\ne0$, the Killing field that defines energy must be chosen among combinations of the static and axial fields, and the ergoregion allows negative energies. The interplay between the normalization problem discussed here and the Penrose process, or superradiance in anti-de Sitter space, deserves further study.
\end{enumerate}

\section*{Acknowledgments}
The author thanks Fide and Steph, for discussions, and support.

\appendix

\section{Circular orbits in the Kottler family}
\label{app:orbits}

Circular orbits are the solutions of $W_L(r)=(\bar\E/m)^2$ and $W_L'(r)=0$, with $W_L$ as in (\ref{eq:radial}). Writing $F\equiv f^2$, the second condition gives $(L/m)^2=r^3F'/(2F-rF')$, and then the first gives $(\bar\E/m)^2=2F^2/(2F-rF')$. For the Kottler family $\tfrac12rF'=\mu/r-\Lambda r^2/3$ and $F-\tfrac12rF'=1-3\mu/r$, which yields (\ref{eq:circular}). Circular orbits require $L^2>0$ and $1-3\mu/r>0$, that is $r>3\mu$ and, for $\Lambda>0$, $r<r_i$.

An orbit is marginally stable when $W_L''=0$ as well, which is equivalent to $dL^2/dr=0$. Differentiating $L^2/m^2=(\mu r^2-\Lambda r^5/3)/(r-3\mu)$ and setting the result to zero gives
\begin{equation}
\mu r(r-6\mu)=\frac{\Lambda}{3}\,r^4(4r-15\mu),
\end{equation}
which is (\ref{eq:marginal}). With $x=r/\mu$ it reads $\Lambda\mu^2/3=h(x)\equiv(x-6)/[x^3(4x-15)]$.

For $\Lambda>0$ we need $h>0$, that is $x>6$. There $h'(x)\propto-(2x-15)(x-3)$, so $h$ increases from $0$ at $x=6$ to its maximum $h(15/2)=12/15^4$ and decreases to zero as $x\to\infty$. There are two roots for $\Lambda\mu^2/3<12/15^4$ and none above, which gives (\ref{eq:mustar}). For small $\mu/\ell$, expanding about $x=6$ gives $r_{\rm ms,in}\simeq6\mu+1944\,\mu^3/\ell^2$, while for large $x$, $h\simeq1/(4x^3)$ gives $r_{\rm ms,out}\simeq(\mu\ell^2/4)^{1/3}$.

For $\Lambda<0$ we need $h<0$, that is $15/4<x<6$, where $-h$ decreases monotonically from $+\infty$ to $0$. There is exactly one root, approaching $x=6$ as $\mu/\ell\to0$ and $x=15/4$ as $\mu/\ell\to\infty$, which gives (\ref{eq:msAdS}).

The energies (\ref{eq:Eorbits}) follow from (\ref{eq:circular}) and $\E=\bar\E/f_i$, with $f_i^{-1}\simeq1+\tfrac32\epsilon$. At the inner edge, $F$ and $1-3\mu/r$ differ from their Schwarzschild values only by terms of order $\mu^2/\ell^2\ll\epsilon$. At the outer edge, with $\mu/r=2^{2/3}\epsilon$ and $r^2/\ell^2=2^{-4/3}\epsilon$, one finds $\ln(\E_{\rm out}/m)\simeq\tfrac32(1-2^{-1/3})\epsilon$. The efficiencies follow directly. We have checked all of these expansions, and the statements about $\mu\sim\mu_\ast$, numerically.

\section{Horizon mass and surface gravities in Schwarzschild--de Sitter}
\label{app:mass}

Along the static family, $f^2(r_b)=0$ gives $\mu=\tfrac12r_b(1-r_b^2/\ell^2)$, so $d\mu/dr_b=\tfrac12(1-3r_b^2/\ell^2)=r_b\kappa_b$, with $\kappa_b=\tfrac12(1/r_b-3r_b/\ell^2)$. The first law with the normalized surface gravity then gives
\begin{equation}
M^b_\Delta=\int_0^{r_b}r\,\kt_b\,dr=\int_0^{\mu}\frac{d\mu'}{f_i(\mu')} .
\end{equation}
With $u=(\mu'/\ell)^{1/3}$ and $\sqrt3\,u=\sin\theta$,
\begin{equation}
\begin{aligned}
\int_0^{\mu}\frac{d\mu'}{\sqrt{1-3(\mu'/\ell)^{2/3}}}&=\frac{\ell}{\sqrt3}\int_0^{\theta_\mu}\sin^2\theta\,d\theta\\
&=\frac{\ell}{2\sqrt3}\left(\theta_\mu-\sin\theta_\mu\cos\theta_\mu\right),\\
\sin\theta_\mu&=\sqrt{3\epsilon},
\end{aligned}
\end{equation}
which is (\ref{eq:Mb}) and agrees with the result of~\cite{CG}. Expanding $(1-3u^2)^{-1/2}$ in powers of $u^2$ and integrating term by term gives the series in (\ref{eq:Mb}). At the Nariai limit, $\theta_\mu=\pi/2$ and $M^b_\Delta=\pi\ell\sqrt3/12$.

The function $Q$ of Eq.~(\ref{eq:Q}) is built as follows. Writing $F=f^2$, the acceleration of the static observers is $a=F'/(2f)$, so $V^2a^2=(F')^2/(4f_i^2)$ and $V^2\Lambda=3F/(\ell^2f_i^2)$. Then
\begin{equation}
f_i^2\,\frac{dQ}{dr}=\frac{F'}{2}\left(F''+\frac{6}{\ell^2}\right),
\end{equation}
and with $F'=2(r_i^3-r^3)/(\ell^2r^2)$ and $F''+6/\ell^2=4(r^3-r_i^3)/(\ell^2r^3)$ this gives Eq.~(\ref{eq:dQ}). Note that $F''(r_i)=-6/\ell^2$, the same quantity that fixes the instability rate (\ref{eq:lambda}). At the horizons $F=0$ and $|F'|/2=\kappa_h$, so $Q(r_h)=\kt_h^2$; at $r_i$, $F'=0$ and $F=f_i^2$, so $Q(r_i)=3/\ell^2=\Lambda$. Monotonicity of $Q$ then gives (\ref{eq:Tbound}). Near the Nariai limit both horizons approach $r_i$, and $\kt_h^2\to Q(r_i)=\Lambda$. For small $\mu$, $\kt_b\simeq(1+\tfrac32\epsilon)/4\mu$ and $|\kt_c|\to1/\ell$.

\end{document}